\documentclass{cernyrep}
\usepackage[T1]{fontenc}
\usepackage[bookmarks, colorlinks=true, linktoc=page, linkcolor=black, citecolor=black, urlcolor=blue]{hyperref}

\usepackage{fancyhdr}
\fancyhfoffset{4 mm}
\fancypagestyle{ARTTITLE}{%
\fancyhf{} 
\lhead{\hspace*{0cm} CERN Accelerator School Proceedings ---
{\it Beam Instrumentation} ---  Split,  Croatia, 2025\hfill}
\lfoot{\hspace{3mm} Available online at \url{https://cas.web.cern.ch/previous-schools}}
\rfoot{\thepage\hspace*{3mm}}
 
}

\usepackage{varwidth}
\usepackage{xcolor}
\usepackage{caption}
\usepackage{caption}
\usepackage{siunitx}
\usepackage{subcaption}
\usepackage{booktabs}
\usepackage{natbib}

\begin{document}

\title{Diagnostics in Light Sources I: Front-end X-ray Beam Position Monitors}
\author{Lorraine Bobb and Claire Houghton}
\institute{Diamond Light Source, UK}

\begin{abstract}
Front-end X-ray Beam Position Monitors (FE-XBPMs) provide non-invasive measurement of photon beam position in synchrotron light sources. This paper presents an overview of their operating principles, design considerations, and implementation at Diamond Light Source. Signal generation via the photoelectric effect, signal processing, and position reconstruction using the Difference-over-Sum method are described, together with calibration techniques based on simulation and beam-based measurements. Practical challenges, including background radiation, and dependence on insertion device parameters, are discussed. The integration of FE-XBPMs into beam stability feedback systems is also outlined. This work highlights key considerations for the reliable operation of FE-XBPMs in modern and future light sources.
\end{abstract}
\maketitle
\thispagestyle{ARTTITLE}

\section{Introduction}

\par Synchrotron light sources are large-scale electron accelerator facilities designed to generate high-brilliance photon beams, typically in the X-ray spectral range, for a wide range of experimental applications on dedicated beamlines. These facilities are in high demand worldwide, with many currently undergoing upgrades from third- to fourth-generation synchrotron light sources. Such upgrades aim to significantly enhance beam brilliance, flux, and coherence through substantial reductions in electron beam emittance~\cite{Shin}. 

\par Free electron lasers (FELs) are another source of synchrotron radiation for beamline user experiments. These accelerators can produce synchrotron radiation with peak power and brightness orders of magnitude larger than synchrotron light sources, due to the \SI{1}{}-\SI{100}{fs} electron bunch length and high degree of spatial and temperal coherence~\cite{Wolski}. However drawbacks exist such as spatial constraints limiting the number of beamlines that may operate in parallel, and reduced repetition rate from the linac.

\par
\begin{figure}[!htb]
   \centering
   \includegraphics*[width=0.8\textwidth]{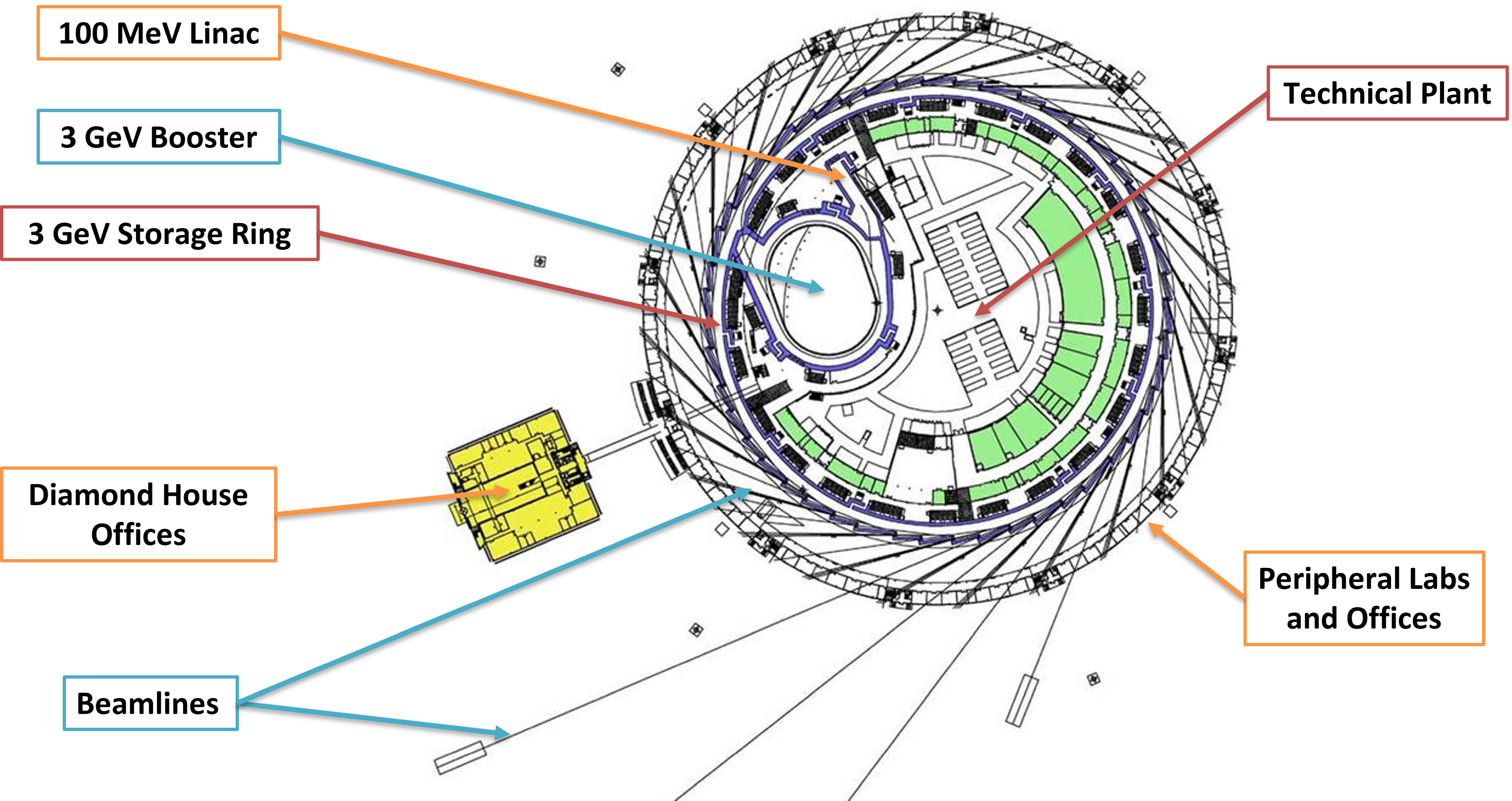}
   \caption{Schematic overview of Diamond Light Source.}
   \label{fig:DLS_schematic}
\end{figure}

 A comprehensive overview of light sources is beyond the scope of this work; readers are therefore directed to~\cite{Turner,Willmott,Wilson} for further details. For the purposes of this report, all examples will be from Diamond Light Source (DLS), UK~\cite{DiamondDesignReport2007}. Diamond is a third generation light source consisting of a linac, booster and storage ring with approximately 38 beamlines shown in Fig.~\ref{fig:DLS_schematic}. Table~\ref{tab:DLS} summarises the electron beam parameters in the storage ring. At present Diamond is preparing to upgrade to a fourth generation synchrotron light source, Diamond-II, with a planned dark period start date in December 2027~\cite{DiamondII_TDR_2022}. 

\begin{table}[!hbt]
   \centering
   \caption{Key storage ring and electron beam parameters for Diamond Light Source~\cite{DiamondII_TDR_2022}.}
   \begin{tabular}{l l l}
       \hline \hline
       \textbf{Parameter} & \textbf{Units} & \textbf{Diamond (with IDs)} \\
       \midrule
            Energy & GeV & 3.0 \\
            Beam current & mA & 300 \\
            Beam lifetime & h & $\sim 10$ \\
            Circumference & m & 561.571 \\
            Harmonic number &  & 936 \\
            RF frequency & MHz & 499.654 \\
            Emittance (horizontal, natural) & pm rad & 3100 \\
            Emittance (vertical) & pm rad & 8 \\
            Energy spread (rms) & \% & 0.107 \\
            Energy loss per turn & MeV & 1.52 \\
            Optimum RF voltage & MV & 2.5 \\
            Natural bunch length (rms) & ps & 11.0 \\
            Average bunch length (rms) & ps & 17 \\
       \hline \hline
   \end{tabular}
   \label{tab:DLS}
\end{table}

\par Beam instrumentation is essential for the operation and optimisation of particle accelerators. In light sources, diagnostics are required not only for precise measurement of the electron beam, but also for accurate characterisation of the emitted photon beams delivered to each beamline. Among these, X-ray Beam Position Monitors (XBPMs) are particularly critical, providing transverse position measurements of the photon beam as it propagates from the accelerator source point to the user experimental sample at the end of the beamline. A range of XBPM implementations have been explored in the literature, including tungsten vane photoelectric designs, diamond-based blade detectors, and grid-XBPM configurations, demonstrating the diversity of approaches to photon beam position measurement in beamline front-ends~\cite{Ilinski,Labat,Yang}. This report concentrates on the tungsten vane photoelectric XBPM design which is most widely used in synchrotron light sources.

\par Although the design of photon diagnostics differs significantly from that of charged-particle diagnostics, there are many commonalities in their underlying principles of operation and in the key beam parameters that must be monitored. The top-level objectives of beam diagnostics are therefore broadly applicable to both charged particle and photon beams, including:
\begin{itemize}
    \item High precision and high accuracy measurements;
    \item Reliable and robust instrumentation;
    \item Non-invasive measurements compatible for user operation i.e. the beam is not disturbed to a level that effects beamline experiments;
    \item Compatibility for feedback systems;
    \item Maintainable and future-proof;
    \item Suitable for low current beam commissioning and nominal user beam.
\end{itemize}


\par In a storage ring, X-rays are generated by the electron beam through synchrotron radiation emitted at either bending magnet source points or insertion devices (IDs), such as undulators and wigglers. Dipole bending magnets produce a broad fan of radiation, whereas insertion devices generate photon beams with significantly higher intensity and coherence. Furthermore, insertion devices allow tunability of the~photon energy and, in some cases, polarisation, through adjustment of the magnetic array configuration and device gap, both of which can be controlled remotely~\cite{Onuki}.

\par
\begin{figure}[t]
   \centering
   \includegraphics*[width=\textwidth]{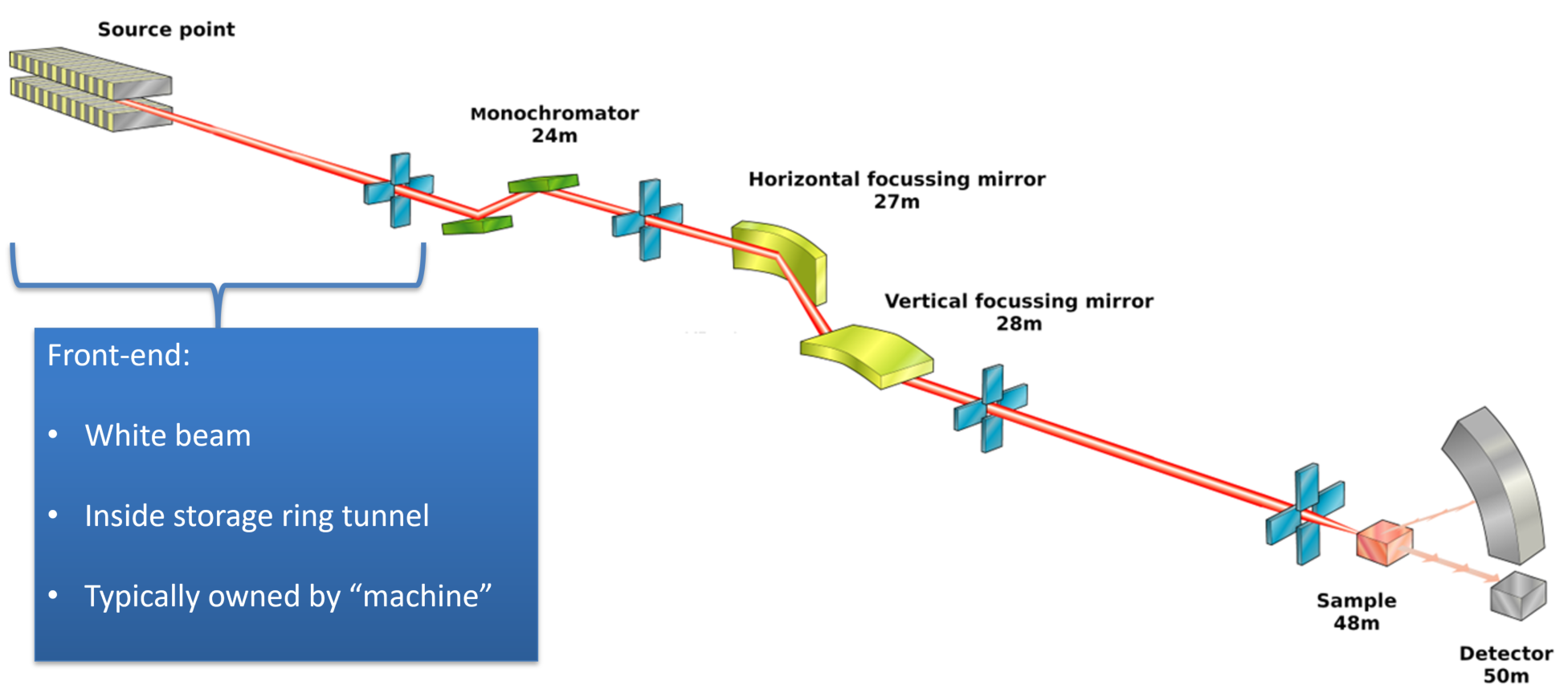}
   \caption{Schematic overview of a beamline~\cite{Diamond_I19_Layout}.}
   \label{fig:Beamline}
\end{figure}

 Figure~\ref{fig:Beamline} shows a simplified beamline with the major components labelled. A beamline originates at the source point and terminates at the experimental station, where the user sample and associated detectors are located. Beamline experiments typically require a narrow bandwidth of photon energies, which is selected by the monochromator. Focussing mirrors are used to steer and focus the beam onto the~sample. 
In medium-scale synchrotron light sources operating at around \SI{3}{GeV}, such as DLS, the~typical source-to-sample distance is on the order of \SI{50}{m}.

\section{Front-end X-ray Beam Position Monitor}

\par
\begin{figure}[!htb]
   \centering
   \includegraphics*[width=\textwidth]{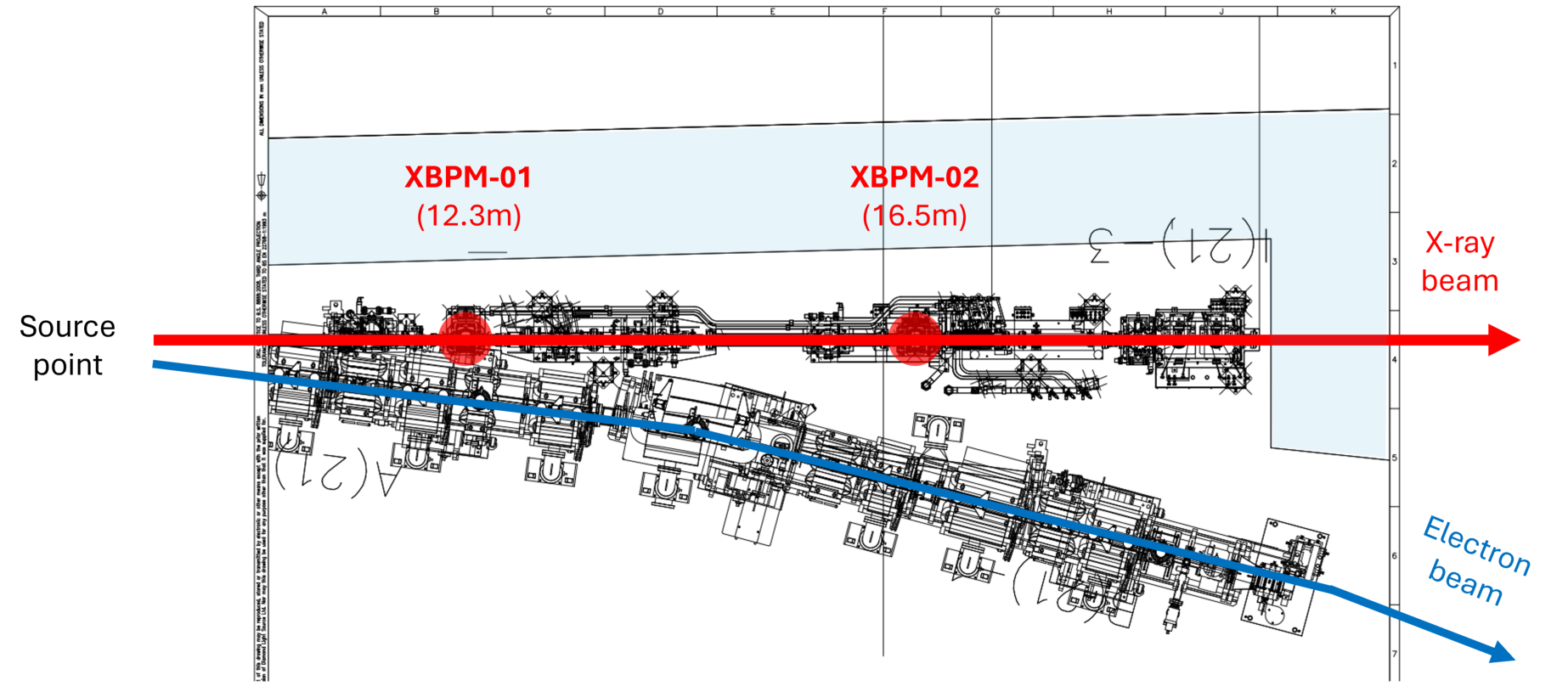}
   \caption{Modified technical drawing of a beamline front end at DLS with the XBPM locations indicated.}
   \label{fig:FrontEnd}
\end{figure}

 Figure~\ref{fig:FrontEnd} presents an overview of the beamline front-end (FE) arrangement alongside the storage ring, showing both the photon and electron beams. At DLS, each beamline is equipped with two front-end X-ray Beam Position Monitors (FE-XBPMs), denoted XBPM-01 and XBPM-02, with the beamline shutter located between them. The use of two FE-XBPMs per beamline serves several key purposes:
\begin{itemize}
    \item Measurement of the transverse beam position and angle;
    \item Cross-checking for consistency between independent measurements;
    \item Providing redundancy in the event of instrumentation failure;
    \item Enabling characterisation of the photon beam at XBPM-01 prior to opening the beamline shutter to the optics hutch.
\end{itemize}

\par The front-end is the most upstream section of the beamline, and is located inside the accelerator tunnel, propagating the unfiltered spectrum of synchrotron radiation emitted from the source point. Owing to the broadband spectral content of the photon beam in the front-end, it is commonly referred to as "white beam" prior to passing through the monochromator. The high power of the white beam in the~front-end necessitates careful engineering to prevent beam-induced damage, particularly in the~event of a~mis-steer of the electron beam in the storage ring which could  cause a change in trajectory of the~photon beam. As a result all equipment within the front-end is designed to withstand white beam operation. 

\par
\begin{figure}[t]
    \centering
    \begin{subfigure}[b]{0.33\textwidth}
        \includegraphics[width=\textwidth]{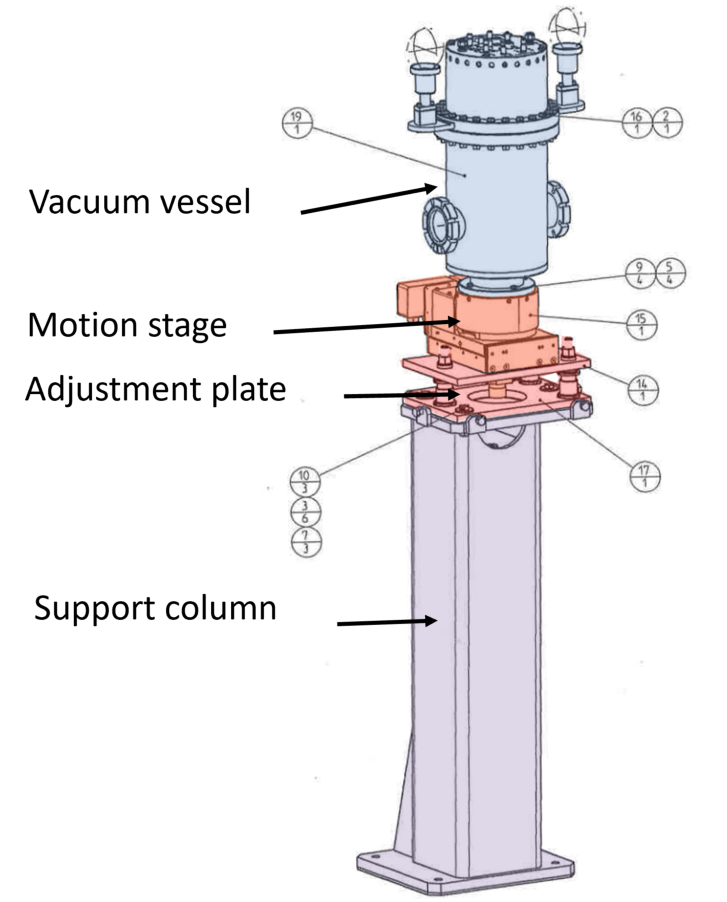}
        \caption{XBPM Assembly.}
        \label{fig:XBPMAssembly}
    \end{subfigure}
    ~ 
    \begin{subfigure}[b]{0.3\textwidth}
        \includegraphics[width=\textwidth]{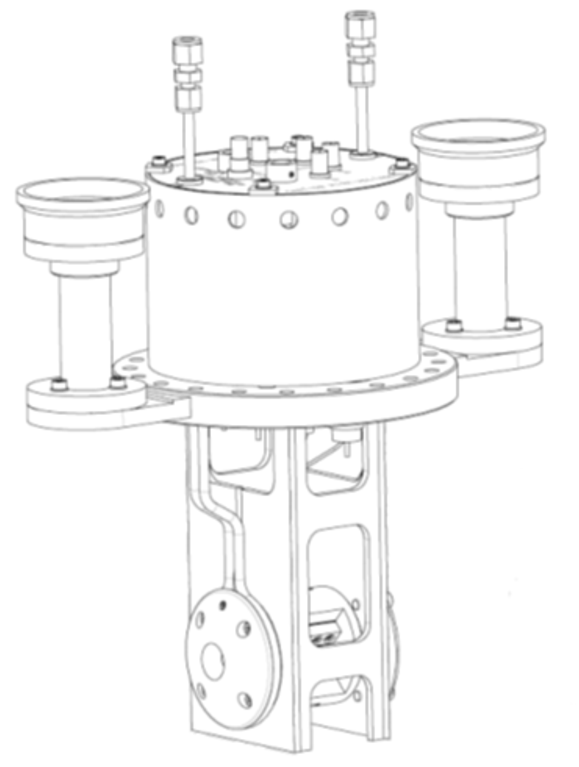}
        \caption{Insert Flange.}
        \label{fig:XBPMInsertFlange}
    \end{subfigure}
    ~ 
    \begin{subfigure}[b]{0.3\textwidth}
        \includegraphics[width=\textwidth]{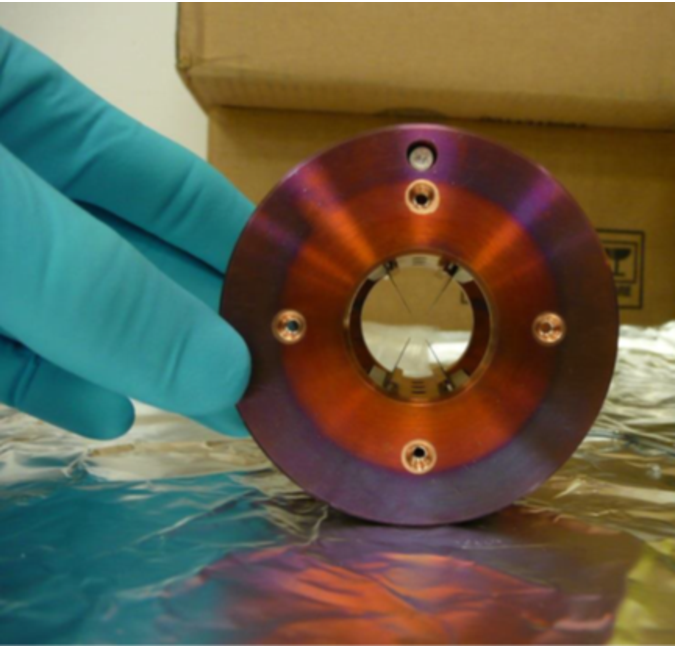}
        \caption{Photograph of an XBPM blade holder with tungsten blades at \SI{60}{\deg} relative to the horizontal plane.}
        \label{fig:XBPMBladeHolder}
    \end{subfigure}
    \caption{Overview of the FE-XBPM (drawings modified from FMB Berlin~\cite{FMBBerlinWebsite} and DLS).}\label{fig:XBPM}
\end{figure}

 A schematic of the XBPM assembly and the insert flange located within the vacuum vessel are shown in Fig.~\ref{fig:XBPM}. The XBPM vacuum vessel is mounted on an independent support column and is connected to adjacent vacuum vessels via upstream and downstream bellows, providing mechanical isolation from external disturbances. These bellows also allow fine adjustment and alignment of the XBPM relative to the photon beam using precision motion stages.

\par Mounted within the insert flange is the XBPM blade holder, which supports four blades (or vanes) (see Fig.~\ref{fig:XBPMBladeHolder}). These blades are typically \SI{0.2}{mm} thick and are manufactured from tungsten or copper, chosen for their high X-ray absorption. To mitigate beam-induced heating, the blades are actively water-cooled. Dual-beam XBPMs have also been developed for beamlines with multiple sources, enabling simultaneous measurement of both photon beams originating from distinct source points~\cite{Bloomer_2}.

\subsection{Blade Positioning and Shadowing}

\par Figure~\ref{fig:BladePositioning} illustrates the blade positioning and  shadowing considerations. Optimal XBPM blade placement is typically chosen such that each blade probes the Full Width at Half Maximum (FWHM) region of the~photon beam, while leaving the central core undisturbed for beamline experiments. However, several additional factors must be considered in the design and positioning of the blades to ensure both performance and operational safety \cite{Ilinski}:
\begin{itemize}
\item The power incident on each blade must remain below the material damage threshold;
\item Shadowing effects between XBPM-01 and XBPM-02 must be avoided to ensure correct operation of both monitors;
\item Sufficient sensitivity to beam motion must be maintained to achieve the required position resolution for accelerator and beamline operation.
\end{itemize}

\begin{figure}[!htb]
    \centering
    \begin{subfigure}[b]{0.4\textwidth}
        \includegraphics[width=\textwidth]{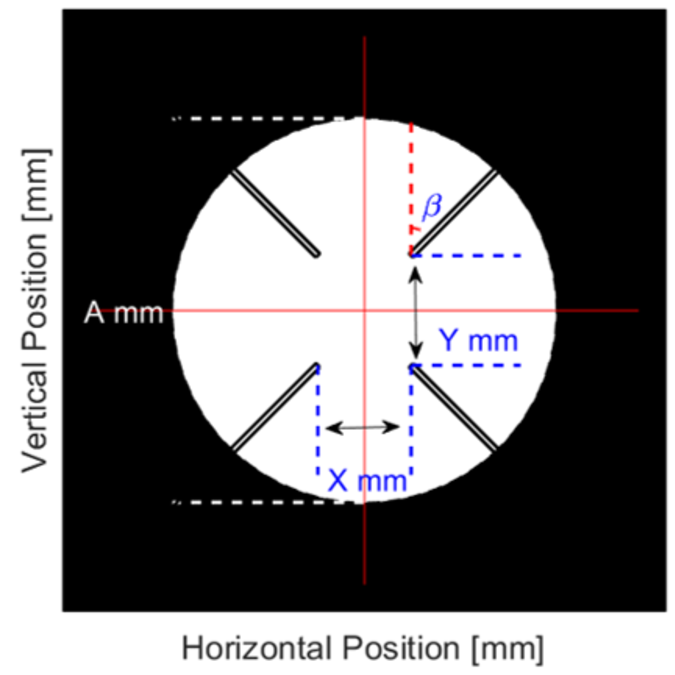}
        \caption{Schematic showing the transverse blade separation $(X,Y)$, blade angle $\beta$ and aperture diameter $A$ of the XBPM.}
        \label{fig:BladePositioning}
    \end{subfigure}
    ~ 
    \begin{subfigure}[b]{0.5\textwidth}
        \includegraphics[width=\textwidth]{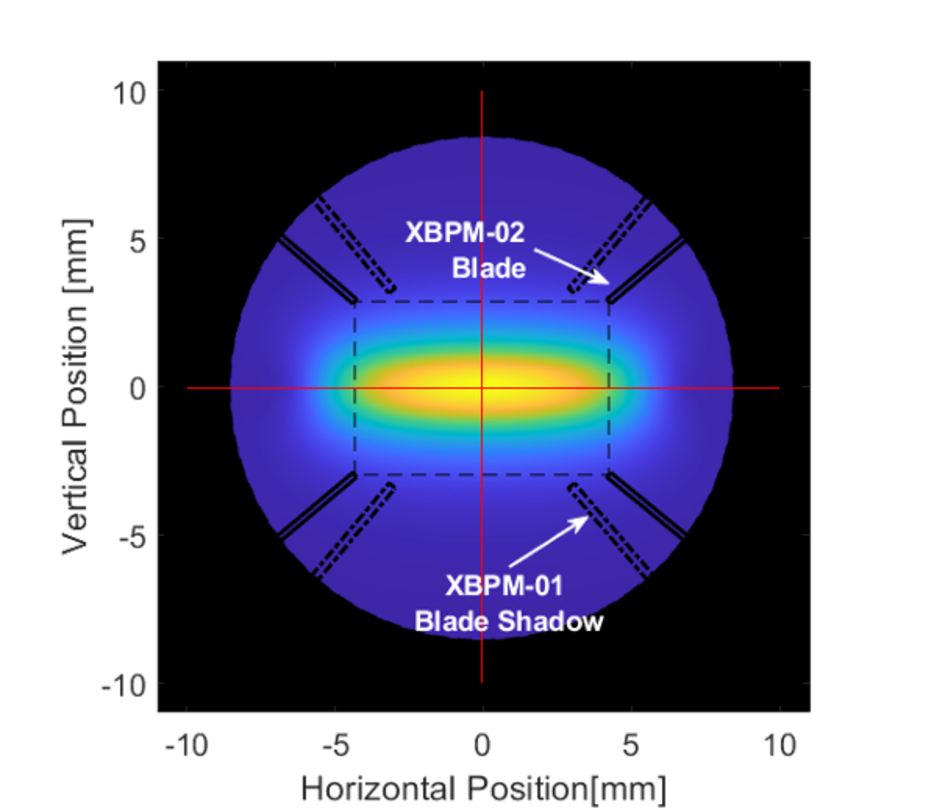}
        \caption{Simulation highlighting the difference in blade positions of XBPM-01 and XBPM-02 to prevent shadowing.}
        \label{fig:Shadowing}
    \end{subfigure}
    \caption{Blade positioning considerations.}\label{fig:BladePositioning}
\end{figure}

\par A negative bias voltage may be applied to the blades to reduce signal crosstalk; however, this is often not required, and FE-XBPMs are commonly operated in a “zero-bias” configuration \cite{Bloomer_3}.

\subsection{Photoelectric Effect}

\par
\begin{figure}[!htb]
   \centering
   \includegraphics*[width=\textwidth]{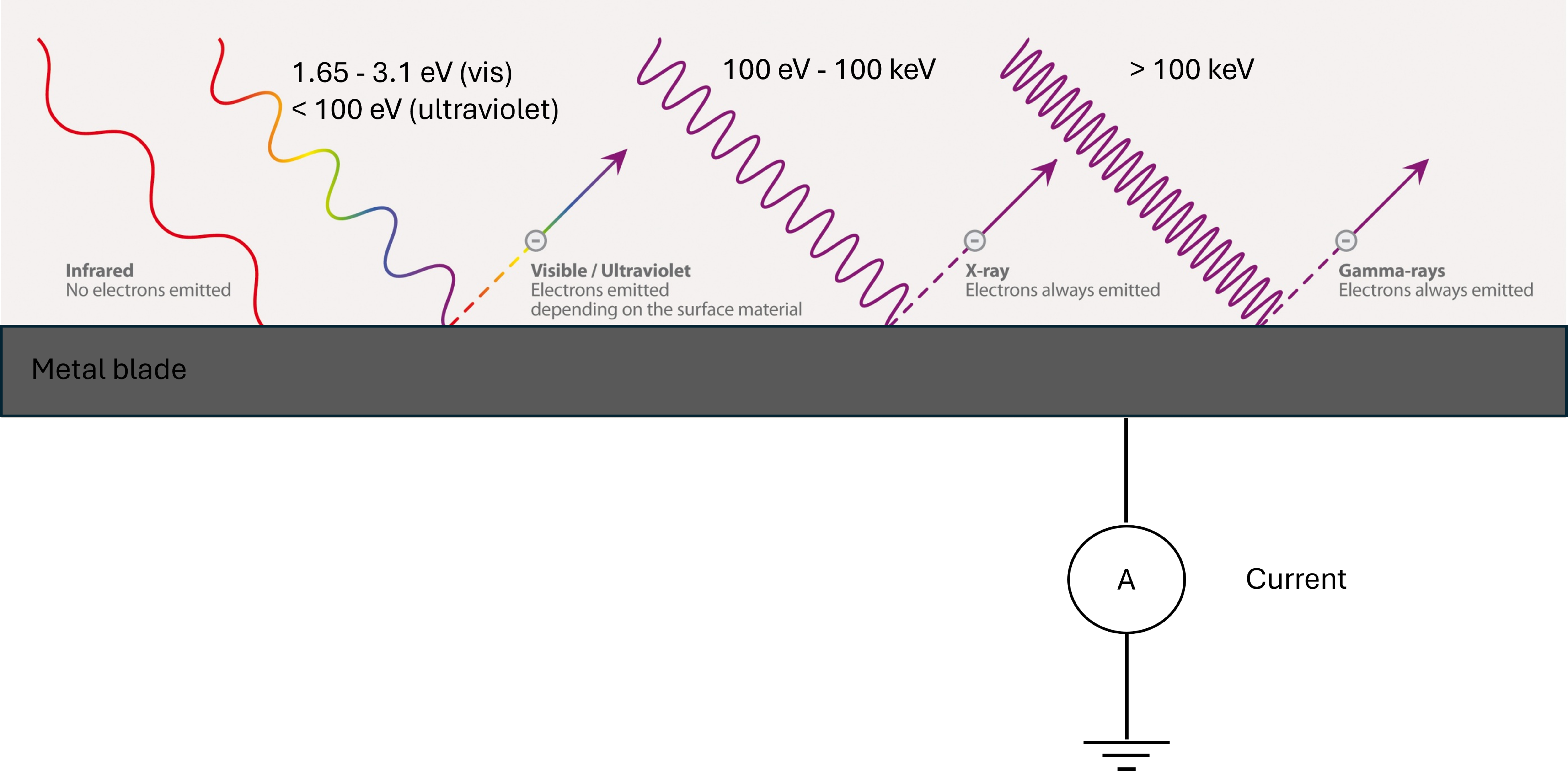}
   \caption{Illustration of the photoelectric effect exhibited by the FE-XBPM blades with exposure to synchrotron radiation (modified from~\cite{ESA_PhotoelectricEffect}).}
   \label{fig:Photoelectric}
\end{figure}

 The photoelectric effect describes the phenomenon in which electrons are emitted from a metal surface when it is illuminated by photons with sufficient energy, as illustrated in Fig.~\ref{fig:Photoelectric}. This emission results in a measurable current. The energy threshold for the photoelectric effect depends on the material; for tungsten and copper, the work functions are approximately \SI{4.5}{eV} and \SI{4.7}{eV} respectively~\cite{Michaelson}. 

\par The Planck relation for conversion of the photon energy $E$ to wavelength $\lambda$ and vice versa is given by 
\begin{equation}\label{eq:photoelectric}
    E= \frac{hc}{\lambda}
\end{equation}
where $h=6.62\times10^{-34}~\mathrm{Js}$ is Planck's constant and $c = 3\times10^8~\mathrm{ms^{-1}}$ is the speed of light in vacuum. Synchrotron radiation is often expressed in units of electronvolts (eV) where $1~\mathrm{eV}=1.60\times10^{-19}~\mathrm{J}$. Therefore it can be useful to rewrite Eq.~(\ref{eq:photoelectric}) as:
\begin{equation}\label{eq:photoelectric_eV}
    E~\mathrm{[eV]}= \frac{1240~\mathrm{[eV\cdot nm]}}{\lambda~\mathrm{[nm]}}
\end{equation}
From Eqs.~(\ref{eq:photoelectric})~and~(\ref{eq:photoelectric_eV}), it follows that X-ray photons incident on tungsten possess sufficient energy to induce the photoelectric effect. By connecting an ammeter to each tungsten blade of the XBPM, this effect can be utilised for diagnostic purposes, as the emitted photoelectrons give rise to a measurable current.

\subsection{Signal Processing and Beam Position Measurement}
\par On insertion device beamlines at DLS, the typical signal current induced on each tungsten blade of the~FE-XBPM is approximately \SI{100}{\micro A}. Using triax cables, each blade current is transmitted from the~FE-XBPM in the accelerator tunnel to the Control and Instrumentation Area (CIA) for conversion and digitisation. In the CIA the signal current is amplified, and converted into a \SI{0}{}-\SI{10}{V} signal using a ENZ-LoCuM-4~\cite{ENZ_LoCuM4}. The signal voltages from the LoCuM are then digitised by an IsaPhoton ADC sampled at \SI{10}{kHz} (developed in-house at DLS).

\begin{figure}[!htb]
   \centering
   \includegraphics*[width=0.22\textwidth]{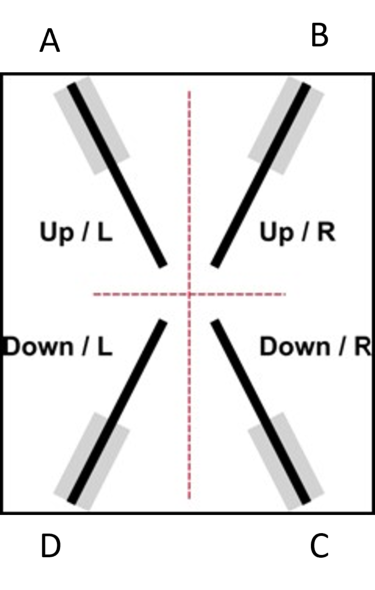}
   \caption{Schematic of the four blades (or pick-ups) in the FE-XBPM used for the Difference-over-Sum calculation for transverse beam position measurement where $L$ and $R$ denote left and right respectively relative to the beam.}
   \label{fig:DiffOverSum}
\end{figure}

\par Similarly to electron beam position monitors in the accelerator, the transverse position of the~photon beam is calculated from the four XBPM blade signals using the "Difference-over-sum ($\Delta/\Sigma$)" method~\cite{Forck2009,Houghton}. Figure~\ref{fig:DiffOverSum} shows a schematic of the XBPM blades, where each blade has a beam induced signal current denoted $A$, $B$, $C$ and $D$. The horizontal $X$ and vertical $Y$ transverse positions of the photon beam may be derived as
\begin{equation}\label{eq:DoSx}
    X~\mathrm{[mm]}= K_x~\left[ \mathrm{\frac{1}{mm}} \right] \cdot \frac{[(A+D)-(B+C)]}{(A+B+C+D)}
\end{equation}

\begin{equation}\label{eq:DoSy}
    Y~\mathrm{[mm]}= K_y~\left[ \mathrm{\frac{1}{mm}} \right] \cdot \frac{[(A+B)-(C+D)]}{(A+B+C+D)},
\end{equation}
where $K_{x,y}$ is the scaling factor which converts the relative beam position measurement from the signal amplitudes of the four blades to an absolute beam position measurement. It should be noted that this scale factor has dependence on the gap and polarisation of the insertion device due to variations in the~transverse beam profile~\cite{Bloomer,vanGarderen}.


\subsection{Calibration}
\par
\begin{figure}[!htb]
   \centering
   \includegraphics*[width=0.75\textwidth]{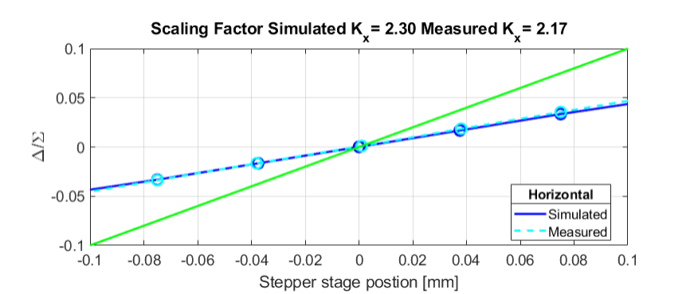}
   \caption{XBPM calibration~\cite{Houghton2025PhotonDiag}.}
   \label{fig:ScalingFactor}
\end{figure}

 The scaling factor may be determined through simulation using the Synchrotron Radiation Workshop (SRW)~\cite{Chubar} or beam based measurement as shown in Fig.~\ref{fig:ScalingFactor}~\cite{Houghton2025PhotonDiag}. It is always preferable to validate any simulated calibration through experimental beam based measurements. For the FE-XBPMs, the stepper motor stage is moved with respect to the  beam and the corresponding relative transverse beam position measurement from the Difference-over-Sum is obtained from the XBPM. Plotting these results as shown in Fig.~\ref{fig:ScalingFactor} the reciprocal of the gradient is the scaling factor. 

\par
\begin{figure}[!htb]
   \centering
   \includegraphics*[width=0.5\textwidth]{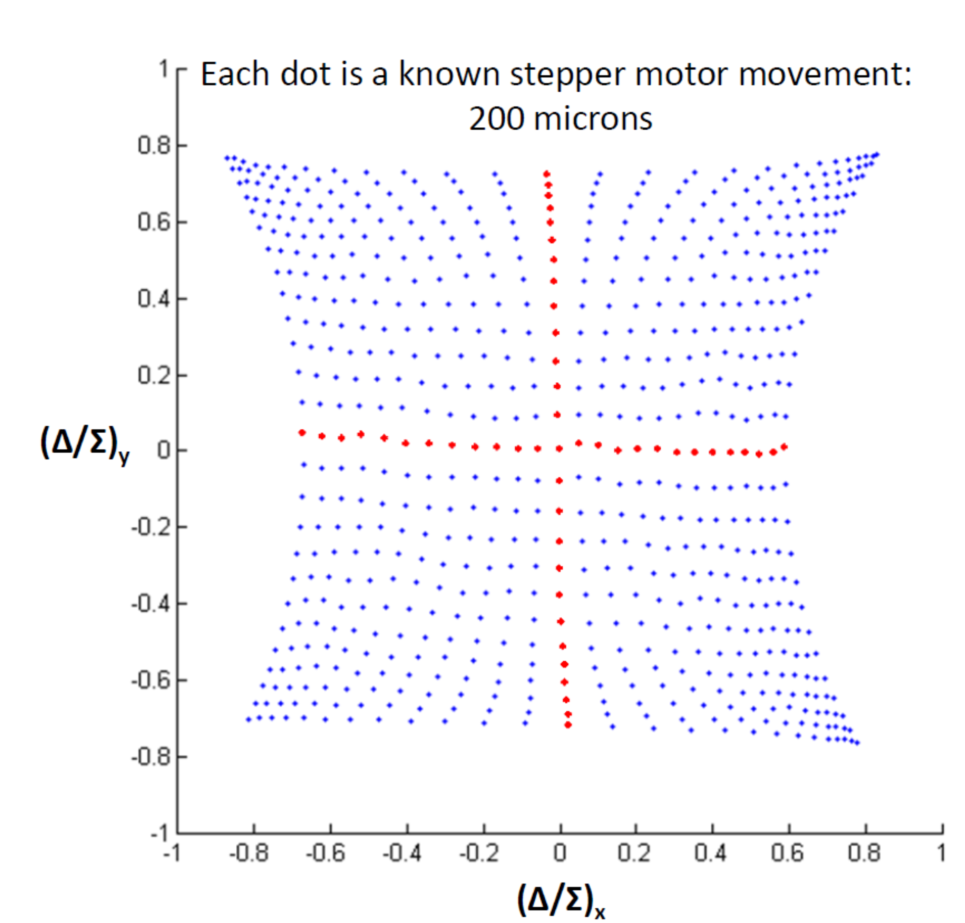}
   \caption{Raster scan showing the pincushion effect (courtesy of C. Bloomer).}
   \label{fig:PinCushion}
\end{figure}

 Calibration must be performed independently for each axis. Beam‑based measurements additionally provide information on roll errors and coupling between the XBPM axes. The scaling factor is nominally constant within the linear central response region of the XBPM; however, at large transverse offsets, non‑linear distortion becomes apparent, as shown in Fig.~\ref{fig:PinCushion}.

\subsection{Background}

\par
\begin{figure}[!htb]
   \centering
   \includegraphics*[width=\textwidth]{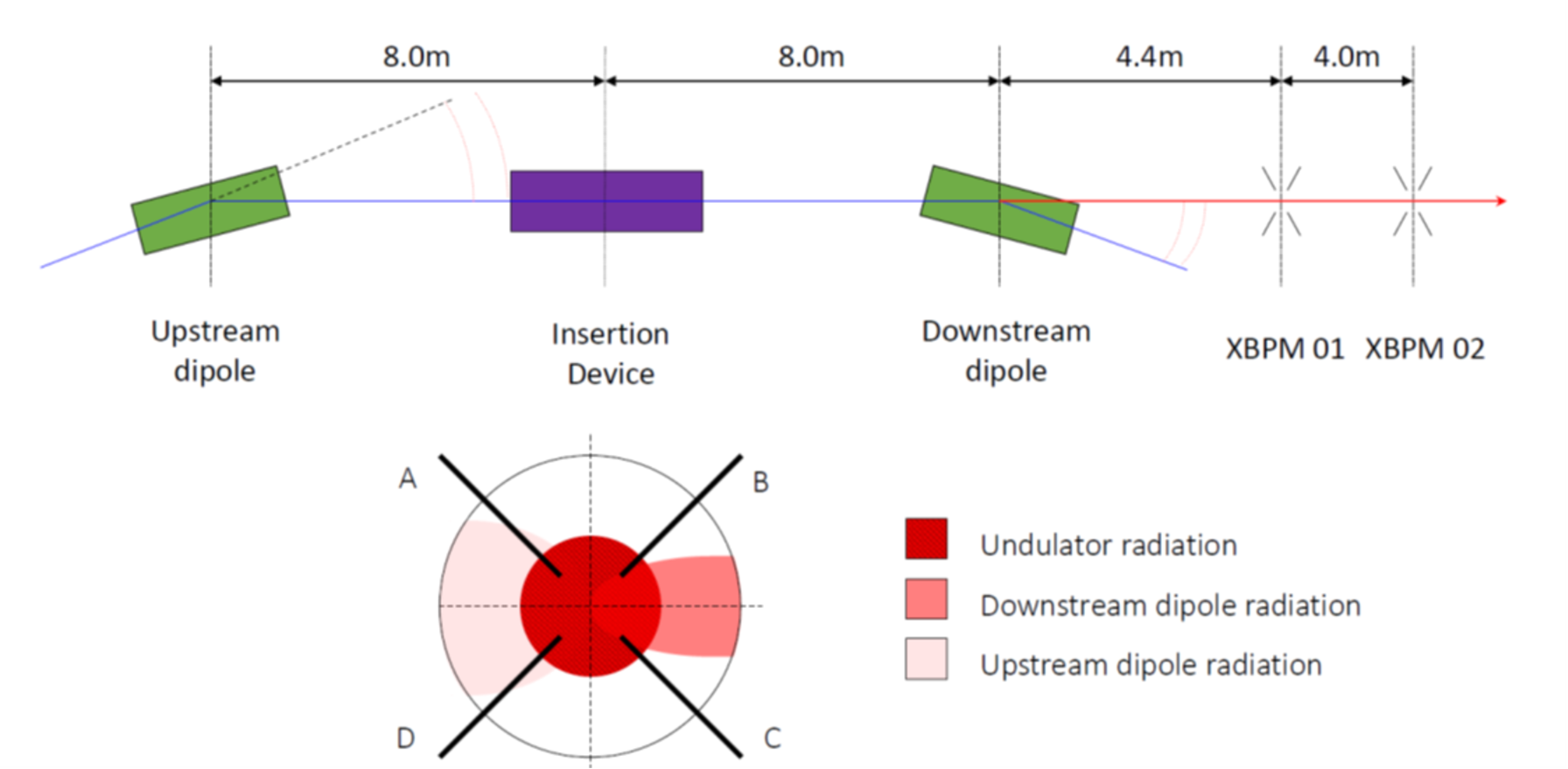}
   \caption{Schematic of the synchrotron radiation background from neighbouring dipole magnets.}
   \label{fig:SRbackground}
\end{figure}

 Insertion devices are located in dedicated straight sections of the storage ring lattice. In addition to ID gap considerations, care must be taken during calibration to account for synchrotron radiation background incident on the XBPM from neighbouring dipole magnets, as illustrated in Fig.~\ref{fig:SRbackground}. Although this dipole radiation is typically several orders of magnitude weaker than the synchrotron radiation originating from the insertion device source point, its asymmetry and variation with ID gap can introduce systematic effects. In particular, changes in the upstream dipole contribution may influence the XBPM calibration and its sensitivity to beam position \cite{Bloomer_4}.

\section{Front-end X-ray Beam Position Monitor Feedback and Steering}

\par Disturbances refer to any effects that may degrade beam stability. Numerous sources of disturbance act on both the electron and photon beams, spanning a wide range of timescales, a subset of which are presented in Table~\ref{tab:beam_disturbances}.

\begin{table}[h]
\centering
\caption{Beam disturbances categorised by dominant timescale in synchrotron light sources.}
    \begin{tabular}{ p{2.5cm} p{4cm} p{7cm}}
        \hline \hline
        \textbf{Timescale} & \textbf{Disturbance Source} & \textbf{Description} \\
        \midrule
        Years        & Mechanical floor drift& Long-term structural changes and floor settling (sagging) \\
        Days         & Seasonal variation    & Thermal expansion and environmental changes due to seasons \\
        Hours        & Atmospheric effects   & Thermal and humidity drift affecting mechanical and electronic stability \\
        Seconds      & Top-up injection      & Beam perturbations during storage ring top-up operation \\
        Milliseconds & Ground vibrations     & Fast mechanical vibrations transmitted through the floor \\
        Milliseconds & Chiller water         & Vibrations and flow-induced noise from cooling systems \\
        \hline \hline
    \end{tabular}
\label{tab:beam_disturbances}
\end{table}

\par
\begin{figure}[!htb]
   \centering
   \includegraphics*[width=\textwidth]{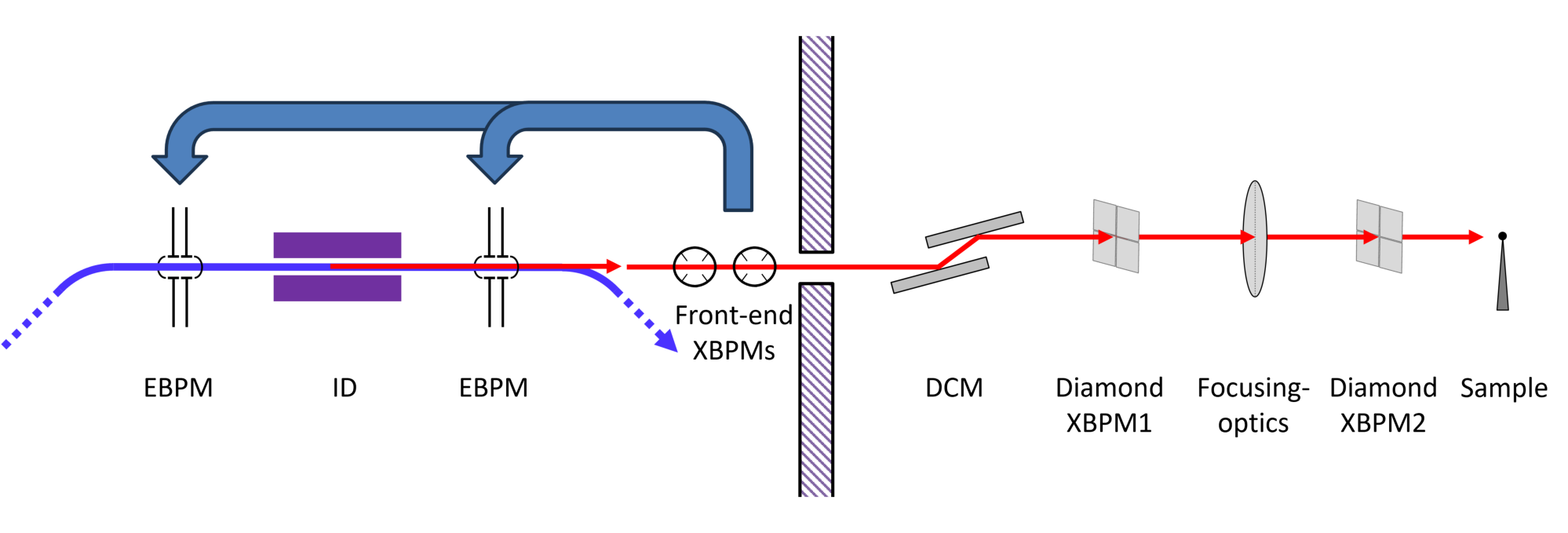}
   \caption{Front-end XBPM feedback to the electron beam.}
   \label{fig:FEXBPMfeedback}
\end{figure}

 To mitigate these disturbances, feedback systems can be employed, in which FE-XBPMs are used in conjunction with electron Beam Position Monitors (EBPMs). For example, to minimise drift of the~photon beam a feedback loop is implemented to adjust the desired position of the electron beam at the EBPMs upstream and downstream of the insertion device. This method can also be used to enable the beamline limited manual adjustment of the photon beam through the front-end to the beamline optics hutch as shown in Fig.~\ref{fig:FEXBPMfeedback}.

\section{Summary}
\par Front-end X-ray Beam Position Monitors provide precise, non-invasive measurement of photon transverse beam position. Their operation is based on the photoelectric effect in metallic blades, with transverse position derived using the Difference-over-Sum method.

\par Accurate performance relies on careful blade design, robust signal processing, and reliable calibration, with beam-based measurements required to validate scale factors and characterise non-linear effects. Background radiation from neighbouring dipoles and dependence on insertion device parameters can introduce systematic errors that must also be considered.

\par FE-XBPMs are integral to beam stability, forming part of feedback systems that correct photon beam motion via the electron beam. As light sources evolve towards tighter stability requirements, continued optimisation of XBPM systems remains essential.

\section{Acknowledgements}
The authors gratefully acknowledge the valuable contributions of Chris Bloomer, formerly of Diamond Light Source. His extensive experience and prior work in X-ray beam position monitor systems have provided important insight and guidance, significantly contributing to the development and technical accuracy of this report.
\bibliographystyle{unsrt}
\bibliography{bib}

\end{document}